\PassOptionsToPackage{colorlinks=true,citecolor=blue,linkcolor=blue}{hyperref}
\documentclass{aa}

\usepackage{hyperref}
\usepackage{keyval}
\usepackage{natbib}
\usepackage{graphicx}
\usepackage{txfonts}
\usepackage{subcaption}        
\usepackage{placeins}          
\usepackage[dvipsnames]{xcolor}
\newcommand{\sbeta}{\sigma_\beta^{\scriptscriptstyle 3D}} 
\newcommand{\sbeff}{\sigma_{\beta_{\mathrm{eff}}}^{\scriptscriptstyle 2D}}  
\newcommand{\dpsi}{\Delta\psi}                    
\newcommand{\sdpsi}{\sigma_{\Delta\psi}^{\scriptscriptstyle 2D}}            
\newcommand{\dtrue}{d_{_0}}            
\newcommand{\strue}{s_{_0}}            
\newcommand{\mutrue}{\mu_{_0}}            

\begin{document}

   \title{Bayesian inference of multifrequency dust polarisation maps with scattering transform statistics}
   \subtitle{Spatial variations of the dust SED in \textit{Planck}-like simulations}

   \author{Sébastien Pierre\inst{1}, Erwan Allys\inst{1,2}, Léo Vacher\inst{3}, François Levrier\inst{1} \and François Boulanger\inst{1}
   }
   \authorrunning{S. Pierre et al.}

   \institute{Laboratoire de Physique de l’École Normale Supérieure, ENS, Université PSL, CNRS, Sorbonne Université, Université Paris Cité, Observatoire de Paris,
75005 Paris, France.
\and
    Institut universitaire de France.
\and
    Université Paris-Saclay, CNRS/IN2P3, IJCLab, 91405 Orsay, France.
}

   \date{\today}

\abstract{Spatial variations of the polarised dust spectral energy distribution (SED) are a major concern for the search for primordial cosmic microwave background (CMB) $B$-modes, as they could be misinterpreted as a cosmological signal. These variations are however difficult to characterise, since only a few noisy polarised channels trace dust in currently available surveys. We propose a new Bayesian method to characterise these SED variations from noisy \textit{Planck} data at 217 and 353\,GHz. We formulate this task as an inverse problem, where noise and CMB are additive contaminants. We solve it using a recently introduced approach, in which scattering transform (ST) statistics provide a low-dimensional representation of the signal. Cross-ST statistics between frequencies capture inter-frequency information. We perform the inference in the ST space, where we recover a posterior distribution over multifrequency models of the polarised dust emission, from which samples of the polarised maps are drawn. Such samples give access to uncertainties, and allow them to be propagated to any quantity derived from the
maps. We validate the method on simulated dust emission at 217 and 353\,GHz, with the signal-to-noise ratio of \textit{Planck} data at full resolution in bright regions at intermediate Galactic latitudes. We show that the posterior samples reproduce the statistics of each map, and the relations between maps. They provide realistic models of the multifrequency dust emission from noisy observations, in both its spatial and its spectral complexity. These results pave the way for mapping the polarised dust SED, and for building multifrequency models of dust, from \textit{Planck} data and upcoming surveys.}


   \maketitle
   \nolinenumbers

\section{\label{sec:introduction}Introduction}

Detection of primordial $B$-modes in the polarisation of the cosmic microwave
background (CMB) is a flagship goal of modern cosmology. At linear order, scalar
perturbations generate no $B$-modes, and detecting such modes would be a direct hint of new physics, such as the gravitational waves expected from
inflation \citep{Kamionkowski1997, Seljak1997}, with an amplitude set by the
tensor-to-scalar ratio $r$. The
current upper limit is $r < 0.032$ at 95\% confidence \citep{Tristram2022}.
Ongoing and upcoming experiments, such as BICEP/Keck \citep{BICEPKeck2021},
SPT \citep{SPT2022}, the Simons Observatory \citep{SO2019} and \textit{LiteBIRD}
\citep{LiteBIRD2023}, aim to improve it by about an order of magnitude.
 
These $B$-modes are buried under polarised Galactic foregrounds, mostly
synchrotron and thermal dust emission, which are about two orders of magnitude
brighter in power \citep{BKP2015, PlanckIV2020}. Component-separation methods recover the CMB from
multifrequency observations, mainly by exploiting the difference between the
spectral energy distributions (SEDs) of the CMB and of the foregrounds. The task
is complicated by the spatial variations of the foreground SEDs. Unmodelled, these variations can bias $r$ or other parameters such as the cosmic birefringence angle \citep{Liu2025, Vacher2025}, yet each extra degree of freedom increases the variance of the recovered CMB \citep{Errard2019}.

A common compromise is to assume that the foreground SEDs
are uniform within regions of pixel or harmonic space. 
Parametric methods fit physically motivated foreground models to the data
\citep{Eriksen2008, Stompor2009}, either over
sky patches or clusters \citep{Errard2019, Puglisi2022, Rizzieri2026,
Kabalan2026}, or in harmonic space \citep{Azzoni2021, Vacher2022, Liu2025}.
Blind methods instead combine the frequency channels without modelling the SEDs
\citep{Cardoso2008, Delabrouille2009, Remazeilles2011}. Their weights can
likewise be estimated separately in regions of pixel or harmonic space \citep{Carones2023,
Carones2026, Viet2026}. Whatever the approach, unmodelled SED variations leave foreground residuals in the recovered CMB, a problem that grows as sensitivity improves.

In the present work, we focus on Galactic thermal dust emission, which dominates
the polarised foregrounds at the frequencies of the \textit{Planck} High 
Frequency Instrument (HFI) \citep{Krachmalnicoff2016}. The dust SED is expected to vary spatially,
due to local changes in grain properties and temperature, as well as averaging 
along the line of sight and within the beam~\citep{Chluba2017, Mangilli2021}. In total intensity,
such variations have been observed over a wide range of scales
\citep{PlanckXI2014}. In
polarisation, the geometry of the Galactic magnetic field adds a further
complication, making the polarisation angle and the $E/B$ ratio frequency dependent~\citep{Tassis2015,Pelgrims2021, Vacher2023a, Vacher2023b, Ritacco2023}. The combined effect of these variations is often summarised as a frequency decorrelation, quantified through the cross-frequency angular power spectra \citep{PlanckL2017, Planck2020, BICEPKeck2021}.
 
Quantifying these variations in polarisation is, however, difficult from available data. Even the \textit{Planck} 217 and 353\,GHz channels, which offer the highest signal-to-noise ratio (SNR) for polarised dust, remain significantly noise-limited. Evidence for decorrelation in these data is still debated \citep{PlanckL2017, Sheehy2018, Pelgrims2021}, and existing constraints rely on power spectra, averages over large regions \citep{Planck2020, Ritacco2023}, or map covariances \citep{Guillet2026}. 

Our approach builds on scattering transform (ST) statistics, which are designed to 
characterise complex non-Gaussian fields such as Galactic dust 
emission~\citep{Mallat2012, Allys2019_RWST}. Computed from successive wavelet 
convolutions and modulus operations, they capture non-linear correlations between the different scales of a field. They have low variance and can be reliably 
estimated from a single map. ST statistics can also fully specify generative models in 
pixel space, from which new maps can be sampled. Such models have been shown to
accurately reproduce the statistical properties of complex physical 
fields~\citep{Allys2020, Cheng2024, Mousset2024}, including multifrequency dust emission~\citep{Regaldo2023}. Building on these properties, recent ST-based algorithms
have been developed to separate polarised Galactic dust emission from noise and other 
components~\citep{regaldo2021new, Delouis2022, Auclair2024, Tsouros2026}. 
\citet{Pierre2026} recast this separation as a Bayesian inverse problem, 
using ST models as an implicit prior on the signal and solving it in the space of ST 
statistics rather than in pixel space.
 
In this work, we extend this framework to multifrequency observations.
Cross-frequency ST statistics capture the spatial correlations of the dust
emission between frequency channels, and thus its frequency dependence. The
objective is to infer a posterior distribution over multifrequency ST models
from noisy observations, and to use it to recover the spatial variations of the
polarised dust SED with their uncertainties. We validate the method on simulated
\textit{Planck}-like observations at 217 and 353\,GHz. The paper is organised as
follows. Section~\ref{sec:data and problem formulation} introduces the quantities used to describe the
SED variations, the simulated observations, and the inverse problem.
Section~\ref{sec:inverse_problem_st} presents the ST statistics, the generative
models built from them, and the inference of the posterior.
Section~\ref{sec:results} validates the posterior samples, and presents the
resulting maps of the SED variations. Section~\ref{sec:conclusion} concludes.

\begin{figure*}[tp]
\includegraphics[scale=1.0]{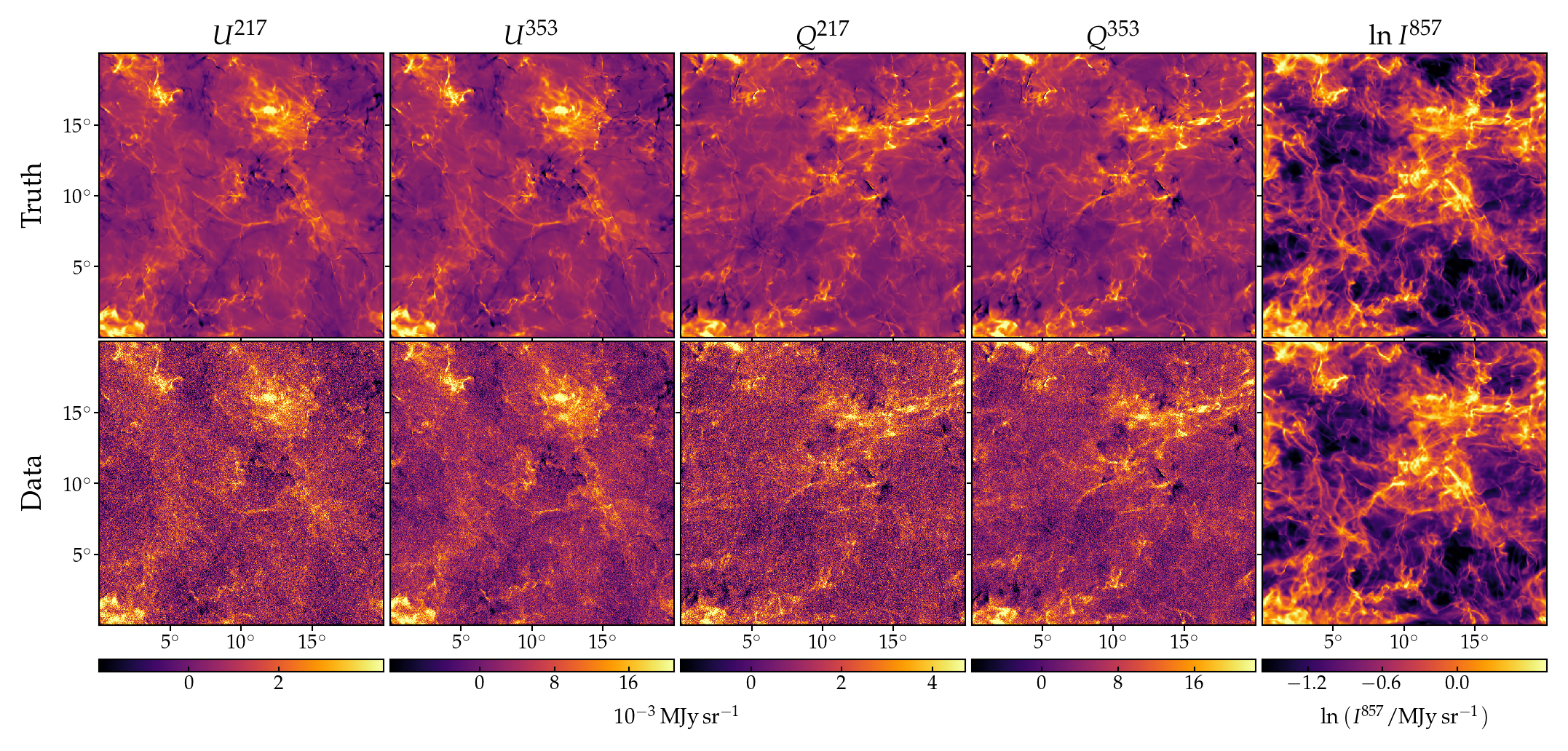}
\caption{\textit{Top}: true simulated fields $\strue = (Q^{217}, U^{217}, Q^{353}, U^{353})$ and $\ln I^{857}$ for the $\sbeff = 0.10$ case, as described in Sect.~\ref{subsec:simulated_observations}. \textit{Bottom}: corresponding contaminated observations $\dtrue$; $I^{857}$ is treated as noiseless.}
\label{fig:truth-data}
\end{figure*}

\begin{figure*}[tp]
\includegraphics[width=1.00\textwidth,height=1.00\textheight,keepaspectratio]{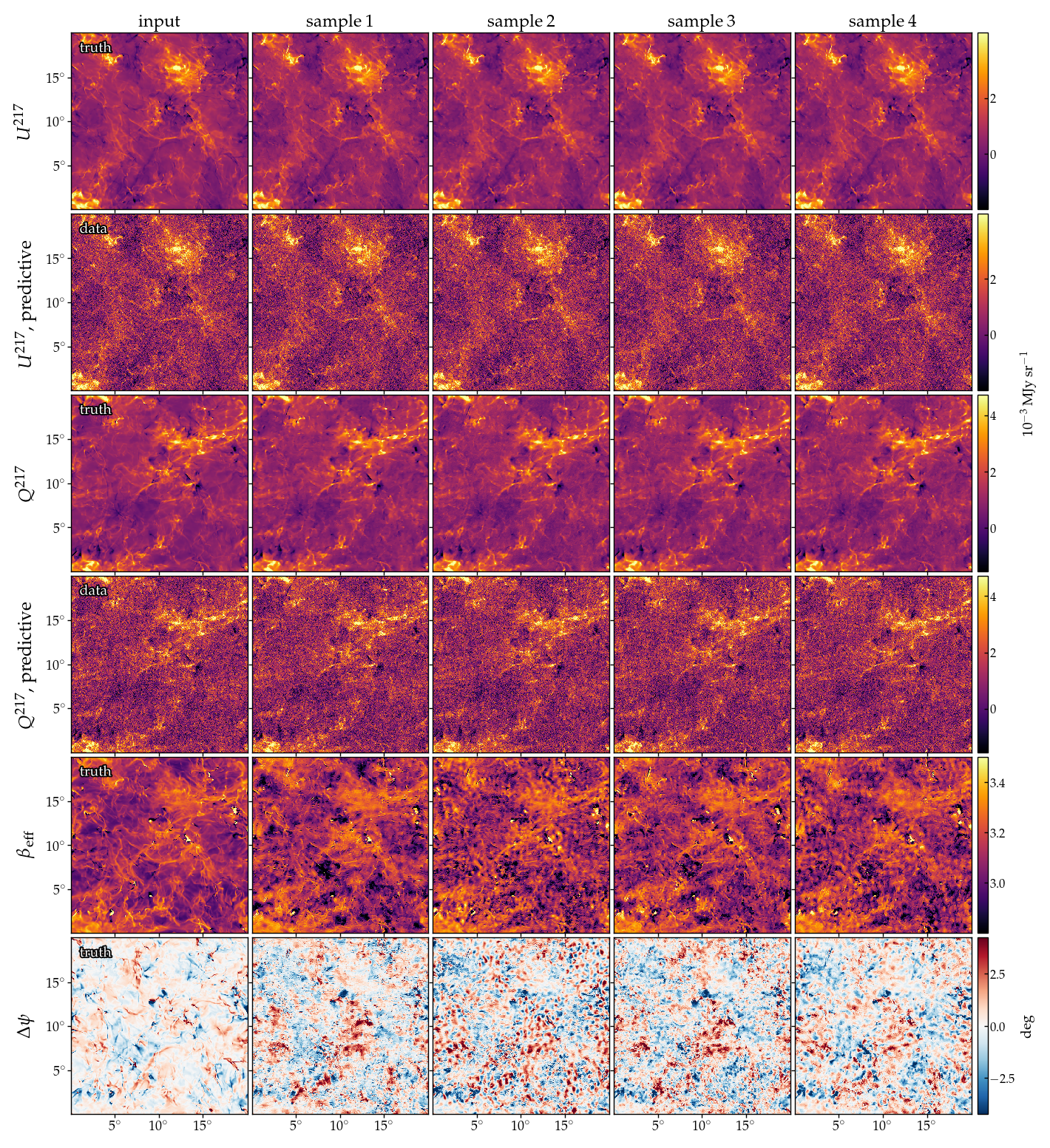}
\caption{Data, truth, posterior and posterior predictive samples for $\sbeff = 0.10$. First and third
rows: true $U^{217}$ and $Q^{217}$ maps (left) and four posterior samples.
Second and fourth rows: observation (left) and four posterior predictive
samples. Last two rows: true $\beta_{\mathrm{eff}}$ and $\dpsi$ maps (left) and
those of the four posterior samples.}
\label{fig:visual_samples}
\end{figure*}

\section{Data and problem formulation}
\label{sec:data and problem formulation}

We show on simulated noisy \textit{Planck}-like observations how the spatial
variations of the polarised dust SED can be estimated. We first introduce the
quantities used to describe these variations (Sect.~\ref{subsec:targets}), then
the simulated data on which we test the method
(Sect.~\ref{subsec:simulated_observations}), and finally formulate the inverse
problem (Sect.~\ref{subsec:problem_formulation}).

\subsection{Characterising the SED with two frequencies}
\label{subsec:targets}

The polarised 2D dust emission is described
at each frequency $\nu$ by the Stokes parameters $Q^\nu$ and $U^\nu$. In 3D, the SED of the contribution of each point to the Galactic $Q$ and $U$ dust emission is commonly modelled by a single modified blackbody (MBB),
\begin{equation}
\label{eq:MBB}
\mathrm{MBB}(\nu) = \nu^{\beta}\, B_T(\nu),
\end{equation}
where $B_T(\nu)$ is the Planck function, and $\beta$ and $T$ are the spectral
index and temperature, which depend on the position.
However, as the 2D polarised emission results from the integration of dust emission with different SEDs and magnetic-field orientations along the line of sight, its SED no longer corresponds to a modified blackbody, and differs between $Q$ and $U$.

Only the 217 and 353\,GHz polarisation channels of \textit{Planck} measure the
polarised dust emission with a significant signal-to-noise ratio. The
other polarised channels are either too noisy or dominated by other components.
We therefore restrict this work to these two frequencies. Instead of describing
the emission by $Q^\nu$ and $U^\nu$, we use an equivalent description in terms
of polarised intensity and angle,
\begin{equation}
\label{eq:P_psi}
P^{\nu} = \sqrt{(Q^{\nu})^{2} + (U^{\nu})^{2}}, \qquad
\psi^{\nu} = \frac{1}{2}\,\mathrm{arctan}\!\left(U^{\nu},\, Q^{\nu}\right)
\in (-90^{\circ}, 90^{\circ}].
\end{equation}

To describe the frequency dependence of dust emission, we define the effective spectral index between
the two frequencies, at each sky position $x$, by $P^{\nu}(x) \propto \nu^{\beta_{\mathrm{eff}}(x)}$, that
is,
\begin{equation}
\label{eq:MBB_eff}
\beta_{\mathrm{eff}}(x) = \frac{\ln\left[P^{353}(x)/P^{217}(x)\right]}{\ln\left(353/217\right)},
\end{equation}
which describes the combined SED of $Q$ and $U$, through the polarised intensity. Unlike $Q^\nu$ and $U^\nu$, which are signed quantities and can cross zero, $P^\nu$ is positive and its frequency
ratio is therefore well defined. 
The difference between the SEDs of $Q$ and $U$ is then characterised by the difference in polarisation angle
\begin{equation}
\label{eq:delta_psi}
\dpsi(x) = \psi^{353}(x) - \psi^{217}(x) \in (-90^{\circ}, 90^{\circ}],
\end{equation}
wrapped into this interval since polarisation angles are defined modulo
$180^{\circ}$.
 
Our targets are the maps $\beta_{\mathrm{eff}}(x)$ and $\dpsi(x)$. We denote by $\sbeff$ the standard deviation of $\beta_{\mathrm{eff}}$ over the map, which we use to quantify the amplitude of the SED variations in a simulation.

\subsection{Simulations and mock observations}
\label{subsec:simulated_observations}

To test whether these quantities can be recovered, we apply the method to
simulations in which the SED variations are known. We use the dust simulations
of \citet{Regaldo2023}, to which we refer for details. They are built from a
magnetohydrodynamic simulation of the diffuse interstellar medium. Each cell of
the simulation emits as a modified blackbody (Eq.~\ref{eq:MBB}), with its own
spectral index $\beta$ and temperature $T$. Both are Gaussian distributed, with
means of 1.5 and 15\,K, and are assigned according to the local gas density. The
spectral index increases with the density, and the temperature decreases with
it. The Stokes maps are obtained by integrating the emission along the line of
sight. The standard deviation $\sbeta$ of $\beta$ sets the amplitude of the SED
variations, while that of $T$ is fixed to 1\,K. Simulations with different
amplitudes are obtained by varying $\sbeta$. Setting both standard deviations to
zero gives a simulation with a uniform SED. After integration along the line of
sight, the variations of $\beta_{\mathrm{eff}}$ are smaller than $\sbeta$, and
we label each simulation by its $\sbeff$.

The mock observations are obtained by adding CMB and white instrumental noise to
the simulated dust maps. Writing $s^\nu = (Q^\nu, U^\nu)$ for the polarised dust
signal, they read
\begin{equation}
\label{eq:data_model}
d^{\nu}(x) = s^{\nu}(x) + c^{\nu}(x) + n^{\nu}(x),
\qquad \nu \in \{217, 353\}\,\mathrm{GHz},
\end{equation}
where $c^{\nu}$ is the CMB and $n^{\nu}$ the noise. We define the SNR as the
ratio of the standard deviations of the dust signal and of the noise. We set it
to 1 at 353\,GHz and 0.5 at 217\,GHz. These values correspond to \textit{Planck} data at full resolution, $5'$, in bright regions at intermediate Galactic latitudes.
We also use the simulated total intensity map $I^{857}$ at
857\,GHz, which traces the dust structures that also produce the polarised
emission. Its SNR in such regions is high enough to treat it as
noiseless.\footnote{Residual noise in $I^{857}$ would not affect the method,
provided that it is independent of the contamination of the polarised channels.}
Figure~\ref{fig:truth-data} shows the simulated signal and the mock observations
for $\sbeta = 0.2$, which gives $\sbeff = 0.10$.

\subsection{Problem formulation}
\label{subsec:problem_formulation}
 
A naive estimate of $\beta_{\mathrm{eff}}$ computed directly on the contaminated
data leads to a poor reconstruction. This is due both to the contamination
itself and to the Rice bias, which affects the polarised intensity when it is
formed from contaminated maps \citep{Montier2015}. Our approach is therefore to recover the Stokes maps first, and only then to form $P^\nu$ and $\psi^\nu$.

Recovering the Stokes maps is an inverse problem. We write
\begin{equation}
\label{eq:s_and_d}
s = \left(s^{217},\, s^{353}\right), \qquad
d = \left(d^{217},\, d^{353},\, I^{857}\right),
\end{equation}
and denote by $\strue = (Q^{217}, U^{217}, Q^{353}, U^{353})$ the true signal underlying the observation $\dtrue$.
Being noiseless, $I^{857}$ is not reconstructed and only conditions the
inference. As the contamination is stochastic, $\strue$ cannot be recovered
exactly. We aim instead to sample the posterior distribution of signals
compatible with $\dtrue$,
\begin{equation}
\label{eq:posterior_s}
p\left(s \mid \dtrue\right) \propto p\left(\dtrue \mid s\right) p(s) \, .
\end{equation}
Each sample is a possible realisation of the Stokes maps. The maps of
$\beta_{\mathrm{eff}}$ and $\dpsi$, with their uncertainties, then follow from
these samples. Since no well-motivated explicit prior $p(s)$ is available for such non-Gaussian signals, we follow \citet{Pierre2026} and use ST models as an implicit prior on the dust
emission (Sect.~\ref{sec:inverse_problem_st}).

\begin{figure*}[tp]
\includegraphics[scale=1.0]{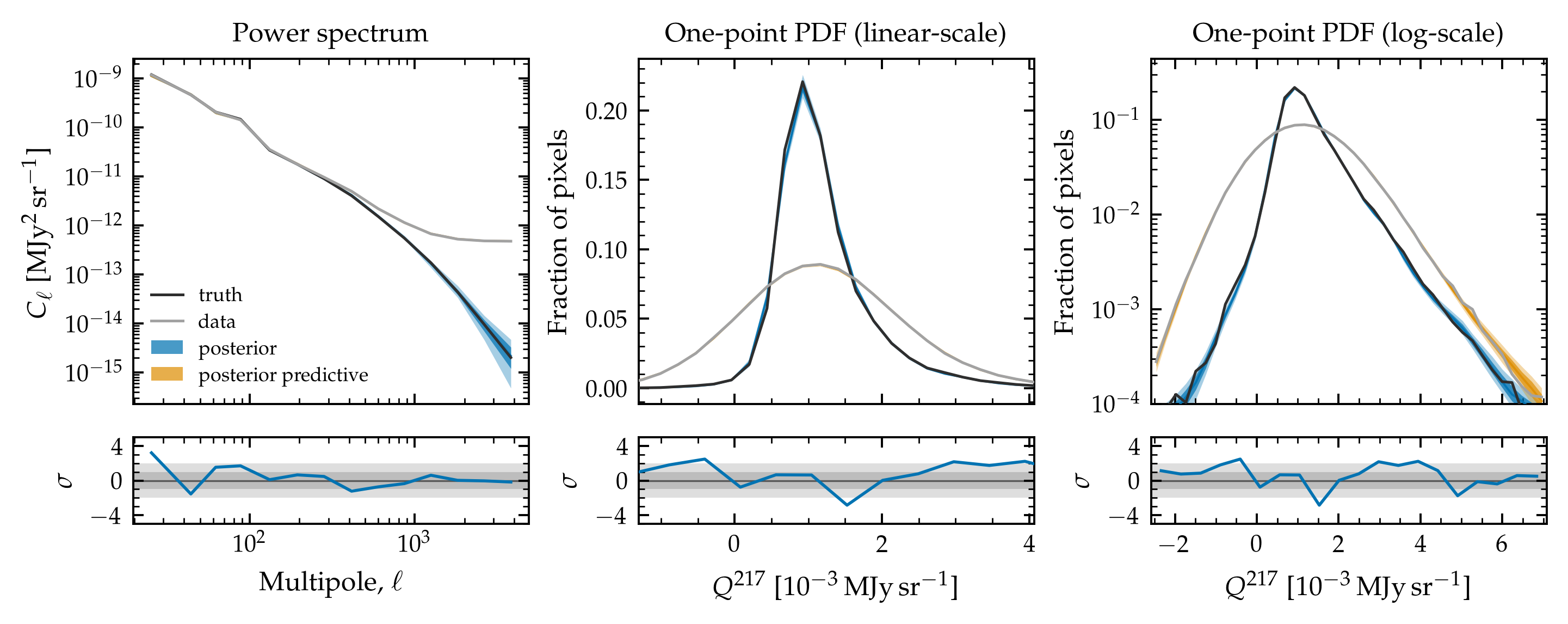}
\caption{Power spectrum (left) and one-point PDF of $Q^{217}$, with linear
(middle) and logarithmic (right) vertical axes, for the truth, the data, the posterior and posterior predictive distributions for $\sbeff = 0.10$. Bottom panels:
deviation of the truth from the posterior mean, in units of the posterior
standard deviation; the grey bands mark $\pm 1\sigma$ and $\pm 2\sigma$.}
\label{fig:posterior_ps_pdf}
\end{figure*}

\section{Inverse problem with scattering statistics}
\label{sec:inverse_problem_st}
 
Rather than directly reconstructing the signal pixel by pixel, we infer an ST model of
it, which is a generative model of the signal defined by a set of ST statistics.
In this section, we first define these statistics and their multifrequency extension (Sect.~\ref{subsec:scattering_transform}), as well as ST models built from them (Sect.~\ref{subsec:generative_model}). We then explain how we infer an approximate posterior distribution over ST models from the data (Sect.~\ref{subsec:posterior_statistics}). We finally show how this posterior yields an approximate posterior in pixel space, from which we
derive the target quantities of Sect.~\ref{subsec:targets} (Sect.~\ref{subsec:approximate_posterior}).
 
\subsection{Scattering transform statistics}
\label{subsec:scattering_transform}
 
We use the scattering covariances \citep{Cheng2024, Morel2023}, one of several
variants of scattering transform statistics \citep{Mallat2012, 
Allys2020}. They characterise non-Gaussian fields by
combining wavelet transforms at different oriented scales, a modulus, and a
final spatial average or covariance, which captures the interactions between
these scales. Since the wavelet transform and the modulus are both contractive,
their sampling variance remains low. They can therefore be estimated efficiently from a single map. We describe them briefly below, and refer to these works for details.

We denote by $\lambda = (j, \theta)$ the dyadic scale $j$ and the orientation
$\theta$ of a Morlet wavelet $w^{\lambda}$, by $\star$ the convolution, by $^*$
the complex conjugate, and by $\langle \cdot \rangle$ the spatial average over
the map. The covariance of two complex fields is
$\mathrm{Cov}[A, B] = \langle AB^* \rangle - \langle A \rangle \langle B^* \rangle$.
The scattering covariances of a field $F$ consist of four sets of statistics.
The first two,
\begin{equation}
    \begin{aligned}
      S_1(\lambda) & = \left\langle \left| F \star w^{\lambda} \right| \right\rangle \, , \\
      S_2(\lambda) & = \left\langle (F \star w^{\lambda})(F \star w^{\lambda})^{*} \right\rangle \, ,
    \end{aligned}
  \label{eq:S1S2}
\end{equation}
involve a single oriented scale. $S_2$ is the wavelet power spectrum, a binned
version, over the wavelet bands, of the two-dimensional Fourier power spectrum
$P(\vec{k})$. $S_1$ is sensitive to the sparsity of the field at each oriented
scale. The last two,
\begin{equation}
    \begin{aligned}
        S_3(\lambda_1, \lambda_2) & = \mathrm{Cov}\left[ F \star w^{\lambda_1}, \, | F \star w^{\lambda_2} | \star w^{\lambda_1} \right], \\
        S_4(\lambda_1, \lambda_2, \lambda_3) & = \mathrm{Cov}\left[ | F \star w^{\lambda_3} | \star w^{\lambda_1}, \, | F \star w^{\lambda_2} | \star w^{\lambda_1} \right],
    \end{aligned}
    \label{eq:coeffs_s4}
\end{equation}
couple different oriented scales, and directly capture the non-Gaussian
features, such as coherent filamentary structures, that the power spectrum
misses. These are the auto-statistics of $F$. Cross-statistics between two
fields $F_1$ and $F_2$ are defined for $S_2$, $S_3$ and $S_4$, by replacing the
first occurrence of $F$ by $F_1$ and the second by $F_2$ \citep{Regaldo2023}. In the following, these sets of coefficients are always used together.
 
Cross-statistics between frequencies carry the information on the SED. If the
SED were uniform and the polarisation angle independent of frequency, the
353\,GHz maps would be a rescaled copy of the 217\,GHz ones,
$s^{353} = a\, s^{217}$. All cross-statistics would then be fixed by the
auto-statistics. Spatial variations of $\beta_{\mathrm{eff}}$ and $\dpsi$ break
this proportionality differently at each oriented scale, which the
cross-statistics measure. For instance, the $S_2$ cross-statistics, normalised by the corresponding auto-statistics, are a wavelet analogue of the correlation
ratio between the two frequencies.

In this paper, we work with five maps, $Q$ and $U$ at 217 and 353\,GHz, and $I^{857}$. We compute the cross-statistics between all pairs of them, and the auto-statistics of the four polarised maps. The auto-statistics of $I^{857}$ are not included, since this map is not reconstructed. For a set of $Q$ and $U$ maps at 217 and 353\,GHz, such as the signal $s$ or the observation $d$, we denote by $\phi(s)$ or $\phi(d)$ the vector concatenating all these statistics, computed together with $I^{857}$. With 7 scales and 4 orientations, and after a compression described in \citet[][Appendix~C]{Pierre2026}, this vector contains about $3000$ coefficients.

\begin{figure*}[tp]
\includegraphics[width=\textwidth]{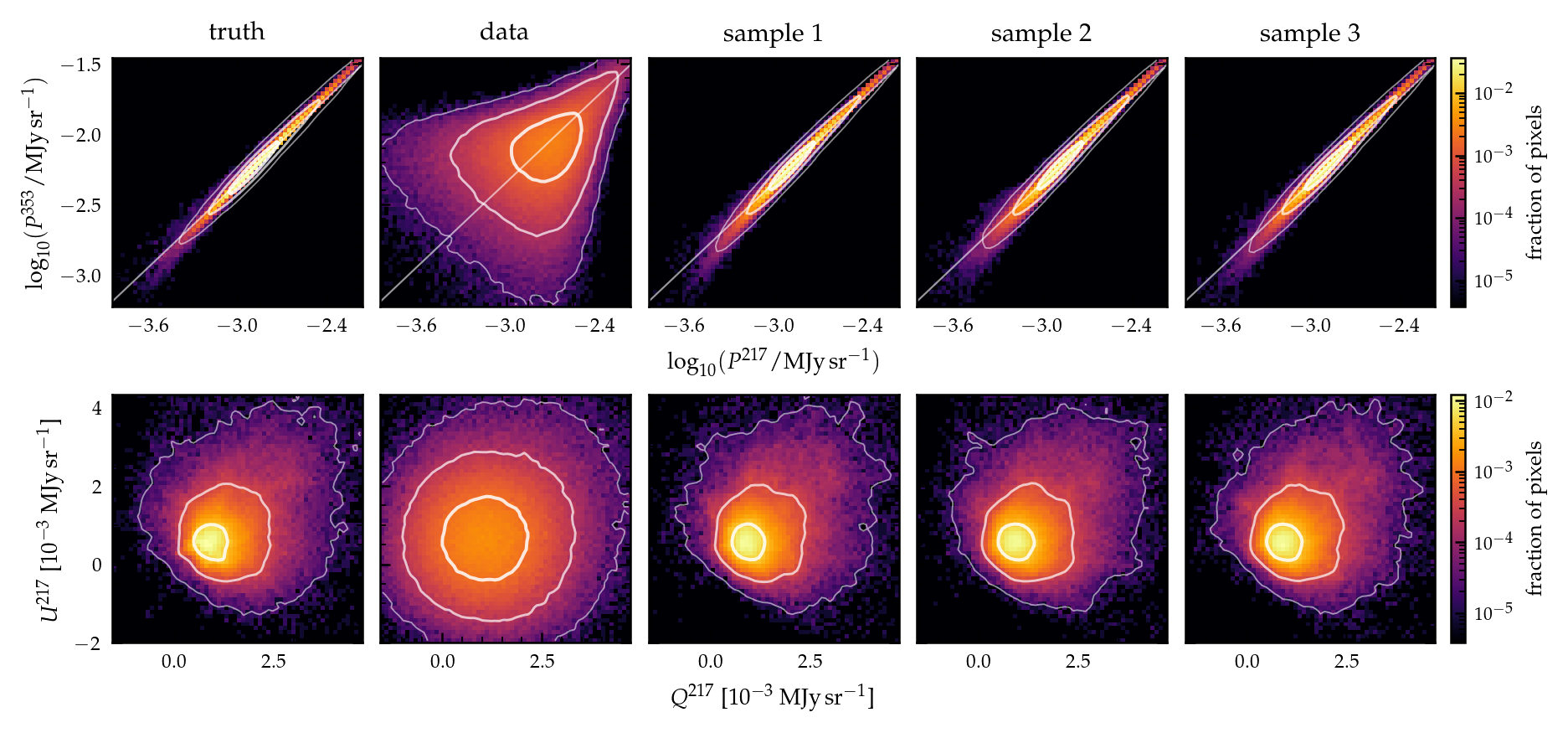}
\caption{Joint distributions of pixel values for the truth, the data and three
posterior samples for $\sbeff = 0.10$. \textit{Top}: polarised intensities, $\log_{10} P^{353}$
against $\log_{10} P^{217}$ ($P$ in MJy\,sr$^{-1}$); the dashed line marks a
uniform SED. \textit{Bottom}: $U^{217}$ against $Q^{217}$. Colours give the
fraction of pixels in each bin, and contours mark the two-dimensional $1\sigma$,
$2\sigma$ and $3\sigma$ levels, enclosing 39, 86 and 99\% of the pixels.}
\label{fig:hist2d}
\end{figure*}
 
\subsection{Generative models from scattering statistics}
\label{subsec:generative_model}

Scattering statistics define efficient generative models, built in the
maximum-entropy framework. Given a vector $\mu$ of statistics, the
maximum-entropy model $p_{\mu}(s)$ is the widest distribution of $s$ whose
expected statistics equal $\mu$, that is, such that
$\mathbb{E}_{s \sim p_{\mu}}[\phi(s)] = \mu$. It imposes these statistics and
assumes nothing else. Since $\phi$ can be estimated efficiently from a single map
(Sect.~\ref{subsec:scattering_transform}), such a model can be built from a
single observation. Sampling $p_{\mu}(s)$ exactly remains costly despite recent
progress \citep{Lempereur2026}. We therefore use the microcanonical
gradient descent approximation \citep{Bruna2019}, in which each sample of $p_{\mu}(s)$, or
\emph{synthesis}, is obtained by gradient descent of $\|\phi(s) - \mu\|^{2}$,
usually from white noise. It has been shown that such syntheses reproduce the morphology, the statistical
properties and the sampling variance of a broad class of non-Gaussian physical
fields \citep{Allys2020, Cheng2024}. This includes multifrequency dust emission and its spectral parameters, when $\mu$ is estimated on a contamination-free map \citep{Regaldo2023}.

In this work, the syntheses aim to produce maps with statistics $\mu$ that are
close to the signal underlying the observation. For this, we start the gradient
descent from the observation $\dtrue$ rather than from white noise. The constraints, written from $\phi(s)$, also include cross-statistics with the noiseless $I^{857}$ map. The model is thus effectively
$p_{\mu}(s \mid I^{857}, \dtrue)$, written $p_{\mu}(s)$ for brevity. Starting from $\dtrue$ and conditioning on $I^{857}$ enable the syntheses to reproduce the observed structures at large scales, where the signal dominates. At the smallest scales, where the noise dominates, they are close to samples of the
maximum-entropy model.

\subsection{Posterior over scattering statistics}
\label{subsec:posterior_statistics}

As shown by \citet{Regaldo2023}, the ST statistics $\mutrue$ of the true signal
define a good model $p_{\mutrue}(s)$ of the multifrequency dust emission. Here,
however, these statistics are unknown, since only the contaminated observation
is available. They must therefore be inferred from it.

A first point estimate of $\mutrue$ can be obtained by gradient descent
in pixel space, following \citet{regaldo2021new, Delouis2022, Auclair2024,
Tsouros2026}. It produces a signal $\tilde{s}$ whose contaminated statistics match
those of the observation, by minimising 
\begin{equation}
  \mathcal{L}(s) = \left\langle \left\| \phi(s + c + n) - \phi(\dtrue) \right\|^{2} \right\rangle_{c,n}
  \label{eq:point_estimate_loss}
\end{equation}
averaged over realisations of the contamination. Its statistics
$\tilde{\mu} = \phi(\tilde{s})$ are then an estimate of $\mutrue$. This point
estimate, however, comes with no uncertainty.
 
In this paper, we instead aim to infer the posterior
\begin{equation}
  p\left(\mu \mid \phi(\dtrue)\right) \propto
  p\left(\phi(\dtrue) \mid \mu\right) p(\mu) \, ,
  \label{eq:posterior_mu}
\end{equation}
where $p(\phi(\dtrue) \mid \mu)$ is the likelihood and $p(\mu)$ the prior. This
posterior differs from that of Eq.~(\ref{eq:posterior_s}) in two ways. The
unknown is no longer the signal $s$ itself, but its ST statistics $\mu$. The
observation also enters only through its ST statistics $\phi(\dtrue)$. The
inference is thus performed entirely in the space of ST statistics, and no
explicit prior $p(s)$ is needed.
 
To estimate this posterior, we need the likelihood
$p(\phi(\dtrue) \mid \mu)$. Unlike $p(d \mid s)$, it has no closed form. It can,
however, be sampled through the forward model
\begin{equation}
  \mu \;\longrightarrow\; p_{\mu}(s) \;\longrightarrow\; s
  \;\longrightarrow\; d = s + c + n \;\longrightarrow\;
  \phi(d) \, ,
  \label{eq:forward_model}
\end{equation}
which maps any $\mu$ to the statistics $\phi(d)$ of a contaminated field. Each
arrow corresponds to one step.
\begin{enumerate}
  \item \emph{Model.} The statistics $\mu$ define the ST model $p_{\mu}(s)$
  (Sect.~\ref{subsec:generative_model}).
  \item \emph{Synthesis.} A signal $s$ is drawn from this model by gradient
  descent (Sect.~\ref{subsec:generative_model}).
  \item \emph{Contamination.} A realisation $c + n$ of the CMB and noise is
  added to $s$, which gives an observation $d$
  (Eq.~\ref{eq:data_model}).
  \item \emph{Compression.} The ST statistics $\phi(d)$ of this observation are
  computed (Sect.~\ref{subsec:scattering_transform}).
\end{enumerate}
In practice, we use a single synthesis $s$ per value of $\mu$, so that the
stochasticity of this forward model comes only from the contamination.
 
We approximate the likelihood, locally around the point estimate $\tilde{\mu}$
obtained from Eq.~(\ref{eq:point_estimate_loss}), as a linear-Gaussian
distribution
\begin{equation}
  p\left(\phi(d) \mid \mu\right) \simeq
  \mathcal{N}\left( \bar{\phi} + J(\mu - \tilde{\mu}),\, \Sigma\right) ,
  \label{eq:linear_gaussian}
\end{equation}
where $\mathcal{N}(a, B)$ denotes a Gaussian distribution of mean $a$ and
covariance $B$. The mean $\bar{\phi}$ and covariance $\Sigma$ of predicted statistics $\phi(d)$ are estimated from realisations of the contamination at $\mu = \tilde{\mu}$ (Appendix~\ref{app:implementation}). Around $\tilde{\mu}$, we linearise the mean predicted statistics as $\bar{\phi} + J(\mu - \tilde{\mu})$. Here, $J$ is the Jacobian of the forward model of Eq.~(\ref{eq:forward_model}),
\begin{equation}
  J = \left\langle \left. \frac{\partial \phi(d)}{\partial \mu}
  \right|_{\mu = \tilde{\mu}} \right\rangle_{c,n}
  \label{eq:jacobian}
\end{equation}
averaged over realisations of the contamination. It measures, to first order, how the statistics $\phi(d)$ of the data respond to a change of the statistics $\mu$ of the signal.
All four steps of the forward model, including the gradient descent of the
synthesis, are differentiable, so that $J$ is computed by automatic
differentiation with JAX \citep{jax2018}.

We combine this likelihood with a Gaussian prior centred on the point estimate,
\begin{equation}
    p(\mu) = \mathcal{N}(\tilde{\mu}, \Sigma_{\mathrm{p}}) .
\end{equation}
Its covariance $\Sigma_{\mathrm{p}}$ is a free parameter, unlike the covariance
$\Sigma$ of the likelihood, which is measured from the contamination. With a
linear-Gaussian likelihood and a Gaussian prior, the posterior is also Gaussian,
\begin{equation}
    p(\mu \mid \phi(\dtrue)) = \mathcal{N}(m, C),
    \label{eq:posterior_st}
\end{equation}
with
\begin{equation}
  C = \left(F + \Sigma_{\mathrm{p}}^{-1}\right)^{-1} ,
  \qquad
  m = \tilde{\mu} + C\, J^{\top} \Sigma^{-1} \left(\phi(\dtrue) - \bar{\phi}\right) ,
  \label{eq:posterior_mean_cov}
\end{equation}
where $F = J^{\top} \Sigma^{-1} J$ is the Fisher matrix. The matrix $F$ carries
the constraint from the data, and $\Sigma_{\mathrm{p}}^{-1}$ that from the
prior. Since we have no prior information in the space of ST statistics, we
choose $\Sigma_{\mathrm{p}}$ wide enough for $\Sigma_{\mathrm{p}}^{-1}$ to be
negligible compared with $F$ in every direction
(Appendix~\ref{app:implementation}). In this limit, the posterior no longer
depends on $\Sigma_{\mathrm{p}}$,
\begin{equation}
  C = F^{-1} ,
  \qquad
  m = \tilde{\mu} + F^{-1} J^{\top} \Sigma^{-1} \left(\phi(\dtrue) - \bar{\phi}\right) .
  \label{eq:posterior_limit}
\end{equation}
The inference then amounts to maximum likelihood over ST models. The mean $m$
corrects the point estimate $\tilde{\mu}$ so that the statistics predicted by
the linearised forward model match the observed ones. For an invertible $J$,
this reads $\bar{\phi} + J(m - \tilde{\mu}) = \phi(\dtrue)$.

Since each $\mu$ defines an ST model $p_{\mu}(s)$, the
posterior $p(\mu \mid \phi(\dtrue))$ of Eq.~(\ref{eq:posterior_mu}) is also a posterior over ST models of the multifrequency dust emission. Although uninformative on $\mu$, the prior $p(\mu)$ induces a strong and well-motivated prior on the signal $s$. Drawing $\mu$ from
$p(\mu)$ and then $s$ from the ST model $p_{\mu}(s)$ defines the implicit prior
\begin{equation}
    p(s) = \int p_{\mu}(s)\, p(\mu)\, \mathrm{d}\mu \, .
\end{equation}
It restricts $s$ to fields with the non-Gaussian properties captured by ST
models, which are able to reproduce those of dust emission (Sect.~\ref{subsec:generative_model}). Working with $\mu$ also reduces the dimension of the problem from about $10^{6}$ pixels to about $3000$ coefficients. This makes the Jacobian and covariance matrices defined above computable.

The linear-Gaussian approximation of the likelihood,
Eq.~(\ref{eq:linear_gaussian}), rests on two assumptions. First, the mean predicted
statistics depend linearly on $\mu$ around $\tilde{\mu}$. Second, their covariance
$\Sigma$ does not depend on $\mu$. The resulting Gaussian posterior, whose
inverse covariance is approximately the Fisher matrix, is known as the Laplace approximation
\citep{MacKay2003}. Both assumptions would hold exactly for a linear forward
model. Here, the contamination is additive, so that the forward model is linear
in pixel space. It is not linear in the space of ST statistics, where the
approximation is only valid near $\tilde{\mu}$. We adopt it because sampling the
posterior with Monte Carlo methods would require at least one synthesis per
step, which is computationally prohibitive for a posterior of this dimension.
This choice is also motivated by \citet{Pierre2026}, where this
approximation was found to hold for ST statistics.

\subsection{Approximate posteriors on derived quantities}
\label{subsec:approximate_posterior}

The posterior of Eq.~(\ref{eq:posterior_st}) is over ST models, whereas our
targets are properties of the signal. However, drawing $\mu$ from
$p(\mu \mid \phi(\dtrue))$ and then $s$ from $p_{\mu}(s)$ yields samples of
\begin{equation}
  \tilde{p}\left(s \mid \dtrue\right) = \int p_{\mu}(s)\,
  p\left(\mu \mid \phi(\dtrue)\right) \mathrm{d}\mu \, ,
  \label{eq:posterior_s_approx}
\end{equation}
which approximates the posterior $p(s \mid \dtrue)$. We recall that $p_{\mu}(s)$ depends implicitly on $\dtrue$ (Sect.~\ref{subsec:generative_model}). For any quantity $g(s)$ derived from the signal, we can similarly define
\begin{equation}
  \tilde{p}\left(g \mid \dtrue\right) = \int \delta\left(g - g(s)\right)
  \tilde{p}\left(s \mid \dtrue\right) \mathrm{d}s \, ,
  \label{eq:pushforward}
\end{equation}
which we sample by computing $g$ on the samples of
Eq.~(\ref{eq:posterior_s_approx}). This propagates both the uncertainty on $\mu$ and the variability of $s$ for a given $\mu$. The quantity $g$ can be a global statistic, such as a power spectrum. It can also be the value of
$\beta_{\mathrm{eff}}$ or $\dpsi$ in a pixel. The mean and standard deviation of these values over the samples then give maps of the SED variations with their uncertainties (Sect.~\ref{subsec:sed_maps}).

Strictly speaking, $\tilde{p}(s \mid \dtrue)$ and $\tilde{p}(g \mid \dtrue)$ are not exact posterior distributions. No prior is defined explicitly on $s$ or $g$. They only receive an implicit one from the ST models. They nevertheless provide an approximation of the true posteriors, whose validity we assess empirically in Sect.~\ref{sec:results}. For simplicity, we call them posteriors in the
following.

\section{Results}\label{sec:results}
 
We apply the method of Sect.~\ref{sec:inverse_problem_st} to three simulations,
which differ by the amplitude of their SED variations, as described in
Sect.~\ref{subsec:simulated_observations}. Two of them have $\sbeff = 0.10$ and
$\sbeff = 0.05$. These values are inspired by the \texttt{d12} and \texttt{d10}
models of PySM \citep{PySM}, respectively, two dust models widely used by the
community. In the third, the SED is uniform to show what we obtain when there is nothing to retrieve. We first validate the posterior on
each map separately (Sect.~\ref{subsec:validation}). We then validate the
relations between maps, which carry the SED variations
(Sect.~\ref{subsec:sed_samples}). For the sake of brevity, these two validations
are shown for $\sbeff = 0.10$ only. We finally present the posterior mean and
standard deviation per pixel of $\beta_{\mathrm{eff}}$ for the three cases
(Sect.~\ref{subsec:sed_maps}). The numerical settings of the inference, and an evaluation of the calibration of the posterior, in the space of ST statistics and in pixel space, are given in
Appendix~\ref{app:implementation}. A comparison with a Wiener posterior, which relies on a Gaussian prior, is given in Appendix~\ref{app:wiener}. The inference takes about four hours per
simulation on an NVIDIA A100  GPU, for the four $512\times512$ maps considered here.

\begin{figure*}[tp]
\includegraphics[width=\textwidth]{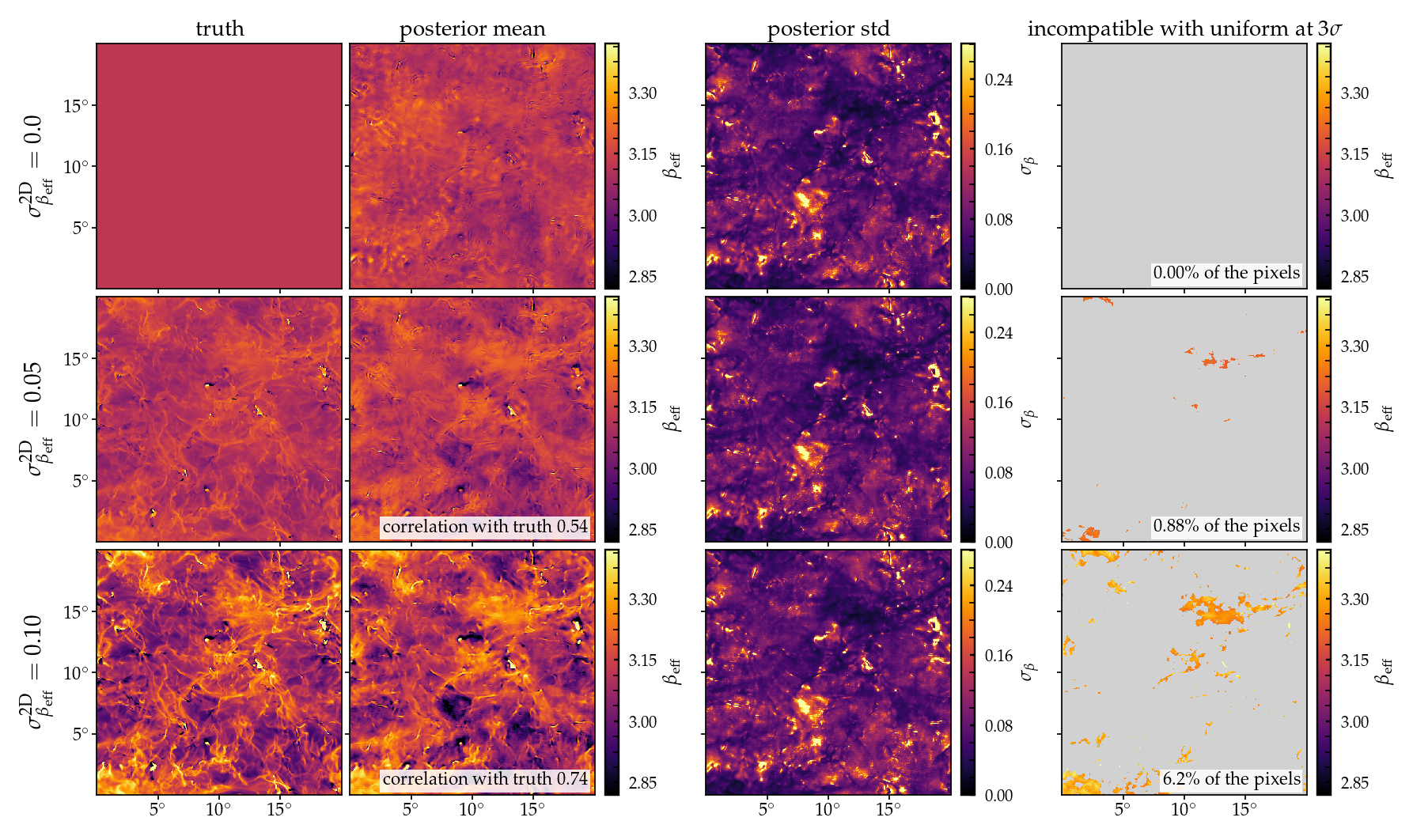}
\caption{Truth, posterior mean and standard deviation of $\beta_{\mathrm{eff}}$ for the three simulations, with $\sbeff = 0$ (top), $0.05$ (middle) and $0.10$ (bottom).
From left to right: true map, posterior mean $\hat{\beta}_{\mathrm{eff}}$,
posterior standard deviation $\sigma_{\beta}$, and posterior mean in the pixels
where $|t| > 3$, with $t = (\hat{\beta}_{\mathrm{eff}} - \beta_{0})/\sigma_{\beta}$. The other pixels are shown in grey, and the fraction of pixels above the threshold is given in each panel. The correlation coefficient between the posterior mean and the true map is given in the second column, for the two simulations with SED variations.}
\label{fig:sed_maps}
\end{figure*}

\subsection{Validation of the posterior: individual maps}
\label{subsec:validation}

We first check that the posterior
$p(\mu \mid \phi(\dtrue))$ provides a good model of each map. As explained in
Sect.~\ref{subsec:approximate_posterior}, the ST posterior allows us to draw from the approximate posterior $\tilde{p}(s \mid \dtrue)$, by first drawing $\mu$ from $p(\mu \mid \phi(\dtrue))$ and then sampling $\tilde{s}$ from the ST model $p_{\mu}(s)$. Adding a realisation $c + n$ of the contamination to each sample gives posterior predictive samples $\tilde{d} = \tilde{s} + c + n$. A good model must satisfy two conditions. The posterior samples $\tilde{s}$ should be consistent with the true signal $\strue$. The posterior predictive samples $\tilde{d}$ should be statistically indistinguishable from the observation $\dtrue$. We show here the results at 217\,GHz, which is the most contaminated channel, and thus the hardest to recover.

Figure~\ref{fig:visual_samples} shows the true $U^{217}$ and $Q^{217}$ maps with four posterior samples $\tilde{s}$ (first and third rows). It also shows the
observation $\dtrue$ with the four corresponding posterior predictive samples
$\tilde{d}$ (second and fourth rows). The posterior samples reproduce well the
morphology of the true signal. Their large-scale structures appear at the
correct positions, as expected from the initialisation of the syntheses from
$\dtrue$ and their conditioning on $I^{857}$ (Sect.~\ref{subsec:generative_model}). The samples differ from one another mainly at the smallest, noise-dominated scales. Pixel by pixel, the uncertainties given by the samples on the Stokes maps are calibrated (Appendix~\ref{app:implementation}). The posterior predictive samples are visually indistinguishable from the observation.

Figure~\ref{fig:posterior_ps_pdf} makes this comparison quantitative, with the
power spectrum and the one-point probability distribution function (PDF) of
$Q^{217}$. The posterior power spectrum follows the truth down to the smallest
scales, where $\dtrue$ is highly dominated by noise. The posterior PDF recovers the narrow core of the true distribution, which the noise broadens in $\dtrue$. The bottom panels show the deviation of the truth from the posterior mean, in units of the posterior standard deviation. For the power spectrum, it stays within two standard deviations, except at the largest scale. For the PDF, it reaches two to three standard deviations in several bins, more often than expected for a calibrated posterior. This effect probably reflects a limit of ST models. The ST statistics do not fully constrain the PDF. The ST posterior is calibrated (Appendix~\ref{app:implementation}), but it is here slightly overconfident for the PDF. These deviations remain small in absolute terms, since the posterior bands are narrow. The posterior predictive samples $\tilde{d}$ are indistinguishable from $\dtrue$ in both power spectrum and PDF.

\subsection{Validation of the posterior: relations between maps}
\label{subsec:sed_samples}

The previous validation concerns each map separately. Two maps can each have the right statistics and still be unrelated to each other. The quantities of
interest, whether $\beta_{\mathrm{eff}}$ or $\dpsi$, however, depend on the relations between Stokes maps.
Figure~\ref{fig:hist2d} (top) shows the relation between the two frequencies,
which sets $\beta_{\mathrm{eff}}$, through the joint distribution of $P^{217}$
and $P^{353}$. In $\strue$, the pixels lie on a narrow ridge around the line of a uniform SED. The width of this ridge is set by the spatial variations of
$\beta_{\mathrm{eff}}$. The noise spreads the pixel distribution of $\dtrue$
over a broad cloud. Each posterior sample $\tilde{s}$, in contrast, recovers
well the narrow ridge of the truth. The bottom row shows the relation between
$Q$ and $U$ at 217\,GHz, which sets the polarisation angle. The noise broadens
the distribution of $\dtrue$ and reduces its asymmetry. Here again, the samples recover the more pronounced asymmetry of the true distribution.

The last two rows of Fig.~\ref{fig:visual_samples} show the
$\beta_{\mathrm{eff}}$ and $\dpsi$ maps of individual posterior samples. They
are computed with Eqs.~(\ref{eq:MBB_eff}) and (\ref{eq:delta_psi}) from the same samples $\tilde{s}$ as in the first and third rows. Each of them is one possible realisation, and not an estimate of the true map. These $\beta_{\mathrm{eff}}$ maps reproduce the main large-scale features of the true map. They also display expected small-scale fluctuations that vary from one sample to the next and are absent from the truth. At small scales, where the noise dominates, the posterior is broad, and any structure compatible both with $\dtrue$ and with the implicit prior of the ST models is allowed. For $\dpsi$, the samples differ even more from one another, and they recover only sparsely the true features.

Global measures of the SED variations are difficult to estimate from the
samples. For example, the standard deviation $\sbeff$ of $\beta_{\mathrm{eff}}$ over the map requires a good estimate in every pixel, including those with the lowest SNR. In a sample, however, the residual noise is not the same at the two frequencies. It does not cancel in the ratio $P^{353}/P^{217}$, and shifts $\beta_{\mathrm{eff}}$ by a different amount in each pixel. This adds a spurious scatter to the map, even where the true SED is uniform. Whatever the sign of these shifts, they can only increase the standard deviation, which is therefore biased upwards. The same holds for $\dpsi$. Appendix~\ref{app:sed_amplitude} quantifies this bias over a range of amplitudes, and shows how it can be measured and removed.

\subsection{Posterior mean and standard deviation of $\beta_{\mathrm{eff}}$}
\label{subsec:sed_maps}

As described in Sect.~\ref{subsec:approximate_posterior}, we compute
$\beta_{\mathrm{eff}}(x)$ on each of $1000$ posterior samples. The mean
$\hat{\beta}_{\mathrm{eff}}(x)$ over the samples gives a pixel-wise estimate,
and the standard deviation $\sigma_{\beta}(x)$ its per-pixel uncertainty.
The corresponding maps of $\dpsi$ are shown in Appendix~\ref{app:dpsi}.

These maps summarise the posterior pixel by pixel. They should not be used as a
template, or to propagate uncertainties. The posterior mean is not a possible
realisation of the signal. Where the data carry little information, it averages
over samples that differ, which smooths the small scales. Its power spectrum,
for instance, is not that of the truth, unlike that of the samples
(Fig.~\ref{fig:posterior_ps_pdf}). Any derived quantity should therefore be
computed on the samples.

Figure~\ref{fig:sed_maps} shows, for the three simulations, the true map of
$\beta_{\mathrm{eff}}$, its estimated posterior mean, its estimated posterior
standard deviation, and the pixels where SED variations are detected. In the two
simulations with SED variations, the posterior mean recovers the large-scale
structure of the true map. For $\sbeff = 0.10$, it also recovers much smaller
scales than for $\sbeff = 0.05$. The posterior standard deviation is nearly the
same in the three simulations. This is expected, since it is mostly set by the local SNR of the $Q$ and $U$ maps, which is almost identical in the three simulations. It peaks where
this SNR is lowest, in regions of low polarised intensity.

The last column locates where SED variations are detected. We compare each pixel
with a uniform value $\beta_0$, taken as the mean of
$\hat{\beta}_{\mathrm{eff}}$ over the map, through
$t = (\hat{\beta}_{\mathrm{eff}} - \beta_0)/\sigma_{\beta}$. A pixel is
considered incompatible with a uniform SED when $|t| > 3$. For calibrated Gaussian uncertainties, 0.27\% of the pixels would pass this
threshold by chance in the uniform case. The uncertainties on $\beta_{\mathrm{eff}}$ are, however, conservative, that is, larger than they need to be (Appendix~\ref{app:implementation}). This comes from the residual noise of the samples (Sect.~\ref{subsec:sed_samples}), which adds
scatter to $\beta_{\mathrm{eff}}$ in each pixel. No pixel is therefore detected in the uniform case. For $\sbeff = 0.05$ and $\sbeff = 0.10$, the fraction reaches 0.88\% and 6.2\%. Both values exceed the 0.27\% expected by chance, even though conservative uncertainties lower the
number of detections. Spatial variations of the SED are therefore detected in
both cases. The detected pixels form coherent regions, which follow the bright structures of the true map.

\section{Conclusion}\label{sec:conclusion}

We have extended to multifrequency observations the Bayesian framework of
\citet{Pierre2026}, which solves inverse problems in the space of ST statistics.
The inference yields a posterior over ST models, which avoids the need for an
explicit prior on the signal in pixel space. Sampling these models gives an
approximate posterior of the maps themselves. This is a richer result than a
single reconstructed map, or than a posterior mean. Samples are what is needed
to quantify uncertainties, and to propagate them to any quantity derived from
the maps. We have applied this method to simulations of polarised dust emission
observed at two frequencies, with the aim of recovering the spatial variations
of the dust SED.

These simulations have the SNR of \textit{Planck} at full resolution in
bright regions at intermediate Galactic latitudes. In
this regime, the posterior samples reproduce the statistics of each map, and the
relations between maps that carry the SED variations. The posterior is calibrated in the space of ST statistics, and pixel by pixel for the Stokes maps. The mean and standard deviation of the samples give pixel-wise maps of $\beta_{\mathrm{eff}}$, with conservative uncertainties. These samples recover the SED variations on much smaller scales than a posterior built on a Gaussian prior
(Appendix~\ref{app:wiener}). To our knowledge, no other method currently maps
the polarised SED variations down to these scales. However, the samples have a limit. Global measures of the SED variations, such as the standard deviation of $\beta_{\mathrm{eff}}$ over the map, are biased upwards by residual noise, although this bias can be measured and removed.

This study is a proof of concept, and the next step is to apply the method to
\textit{Planck} observations of dust emission. 
For interstellar astrophysics, maps of $\beta_{\mathrm{eff}}$ could
show how the properties of aligned grains vary across a region, and how these
variations relate to those observed in total intensity. Maps of $\dpsi$ could
trace the changes of magnetic-field orientation along the line of sight. For
cosmology, the method applied to \textit{Planck} data could provide the
community with new dust models, in the spirit of those of PySM, whose spatial
and spectral complexity would be inferred directly from the data. Such models
could be used to test the robustness of component-separation algorithms against
both kinds of complexity.

The method could also be applied to upcoming experiments such as the Simons
Observatory \citep{SO2019}, \textit{LiteBIRD} \citep{LiteBIRD2023} and FOSSIL
\citep{Aghanim2026}. Their higher SNR should reduce the residual noise in the samples,
and improve the recovery of $\dpsi$, which is only partial here. Their
additional frequency channels could allow the variations of $\beta$ and $T$ to
be separated, at the cost of more cross-statistics.

\begin{acknowledgements}
We sincerely thank A. Tsouros, F. Galliano, S. Clark, I. Grenier and S. Mallat for fruitful discussions.
We are grateful to the developers of the STL library, on which the scattering transform computations of this work rely, in particular D. Tibi, P. Richard and J.-M. Delouis.
This work received government funding managed by the French National Research Agency under France 2030, reference numbers "ANR-23-IACL-0008" and "ANR-25-CE46-6634", as well as from the Paris Region under the DIM ORIGINE funding.
This work was granted access to the HPC resources of MesoPSL financed by the Region Ile de France and the project Equip@Meso (reference ANR-10-EQPX-29-01) of the programme Investissements d’Avenir.
\end{acknowledgements}

\bibliographystyle{bibtex/aa.bst}

\bibliography{bib}

\begin{appendix}

\section{Numerical details and calibration of the posterior}
\label{app:implementation}

This appendix gives the numerical settings of the inference, and evaluates the
calibration of the posterior over ST statistics and maps.

\subsection{Numerical settings}

The scattering covariances are computed with Morlet wavelets, on 7 dyadic scales
and 4 orientations. They are compressed as in \citet[][Appendix~C]{Pierre2026},
to which we refer for details. For the five maps considered here, the vector
$\phi$ contains approximately 3000 coefficients.

The point estimate $\tilde{\mu}$ is obtained by minimising the loss of
Eq.~(\ref{eq:point_estimate_loss}) with L-BFGS-B, for $1000$ iterations. The
average over the contamination uses $200$ realisations.

The likelihood of Eq.~(\ref{eq:linear_gaussian}) requires three estimates at
$\tilde{\mu}$, the mean $\bar{\phi}$, the covariance $\Sigma$ and the Jacobian
$J$. They are obtained from independent realisations $c + n$ of the CMB and
noise. The mean and the covariance only require the statistics of a fixed
synthesis with different contaminations, which are cheap to compute. We use
$3\times10^{6}$ realisations, about 1000 times the number of coefficients. The Jacobian is far more expensive, since each realisation requires differentiating the whole forward model. It is, however, a
mean, which converges with far fewer realisations than a covariance. We use 300
realisations, and checked that the results converged.

The prior covariance $\Sigma_{\mathrm{p}}$ is the identity. We checked that
$\Sigma_{\mathrm{p}}^{-1}$ is negligible compared with the Fisher matrix $F$ in
every direction. Posterior samples are obtained by drawing $\mu$ from
$\mathcal{N}(m, C)$, and then one synthesis for each value of $\mu$. Each synthesis runs for 200 iterations of L-BFGS-B. We use 1000 samples to evaluate the posteriors on any derived quantity.

\subsection{Calibration of the ST posterior}

\begin{figure*}[tp]
\includegraphics[width=\textwidth]{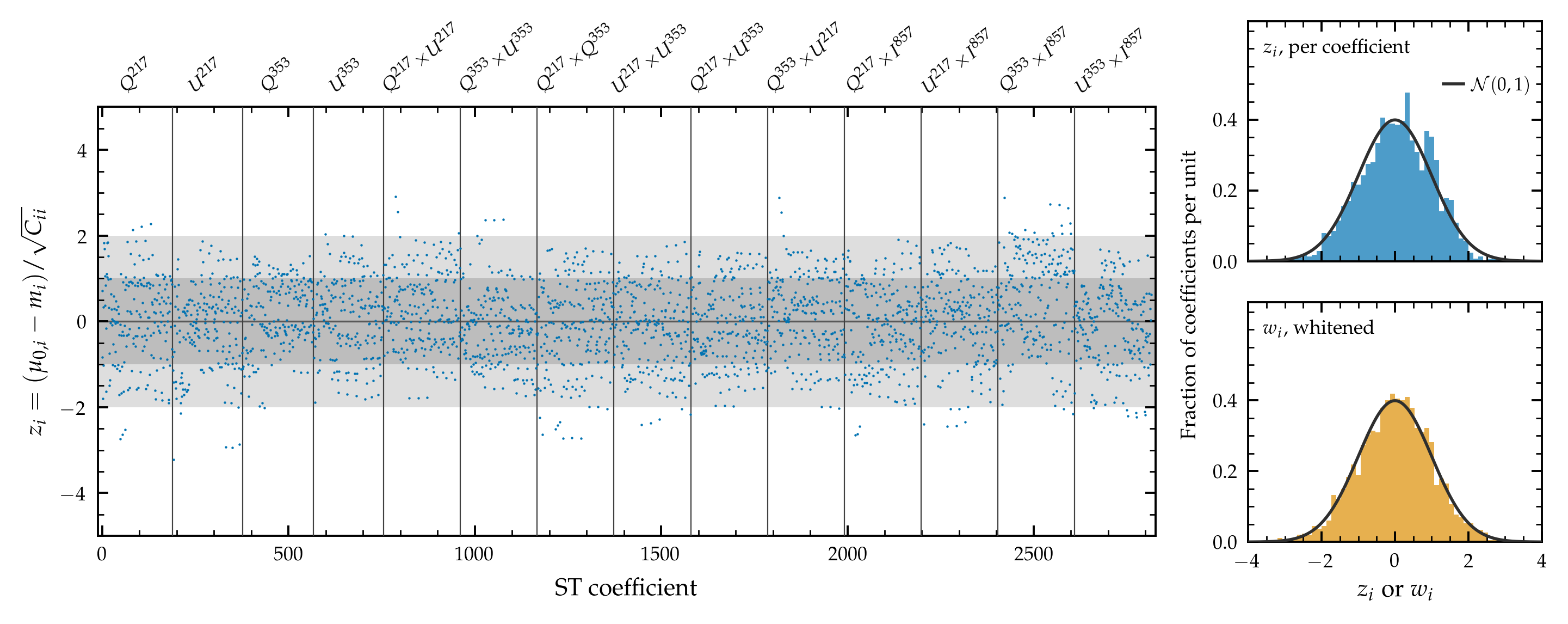}
\caption{Calibration of the posterior over ST statistics, for $\sbeff = 0.10$.
\textit{Left}: $z_i = (\mu_{_0,i} - m_i)/\sqrt{C_{ii}}$ for each ST coefficient
$i$, where $\mutrue$ are the statistics of the true signal, and $m$ and $C$ the
mean and covariance of the posterior. The coefficients are grouped by map for
the auto-statistics, and by pair of maps for the cross-statistics. The grey
bands mark $\pm 1$ and $\pm 2$. \textit{Right}: distributions of $z_i$ (top) and
of the whitened residuals $w_i$ (bottom), with $w = L^{-1}(\mutrue - m)$ and
$C = L L^{\top}$. The black curves are unit Gaussians.}
\label{fig:calibration}
\end{figure*}

The simulations give access to the true signal, and thus to its ST statistics
$\mutrue = \phi(\strue)$. We use them to test the posterior $\mathcal{N}(m, C)$
in two ways. Figure~\ref{fig:calibration} shows both tests for $\sbeff = 0.10$.

The first test considers each coefficient separately, through
\begin{equation}
  z_i = \frac{\mu_{_0,i} - m_i}{\sqrt{C_{ii}}} \, .
\end{equation}
It compares the error on each coefficient with its own posterior standard
deviation. For a calibrated posterior, $z$ has zero mean and unit variance. This
test only involves the diagonal of $C$. The ST coefficients are, however,
strongly correlated. A posterior could therefore have the right uncertainty on
each coefficient, and still have the wrong correlations between them. These
correlations matter, since the posterior samples are drawn from the full
covariance $C$.

The second test takes them into account. We write $C = L L^{\top}$, and compute
the whitened residuals
\begin{equation}
  w = L^{-1} (\mutrue - m) \, .
\end{equation}
This change of variables removes the correlations described by $C$. If $C$ is
correct, the components of $w$ are independent, with zero mean and unit
variance. If its correlations are wrong, some components of $w$ are too large or
too small, even when each $z_i$ looks correct.

In Fig.~\ref{fig:calibration}, the distributions of $z$ and of $w$ both follow a
unit Gaussian closely. The posterior thus appears calibrated, both in the
uncertainty of each coefficient and in the correlations between them.

\subsection{Calibration in pixel space}
\label{app:calibration_pixel}

The samples in pixel space are obtained from the ST statistics through the
gradient descent of the synthesis (Sect.~\ref{subsec:generative_model}).
Calibration in the space of ST statistics therefore does not guarantee
calibration in pixel space. To evaluate the latter, we compute, for each pixel
of a map, the rank of the true value among the 1000 posterior samples,
normalised between 0 and 1. If the posterior is calibrated, the truth is statistically one more sample, and these ranks are uniformly distributed over the map. If the samples are too dispersed, the truth falls near their centre, and the ranks concentrate around 0.5. If they are too narrow, the
ranks accumulate at 0 and 1. Unlike the previous test, this one does not assume
a Gaussian distribution in each pixel.

\begin{figure*}[tp]
\includegraphics[width=\textwidth]{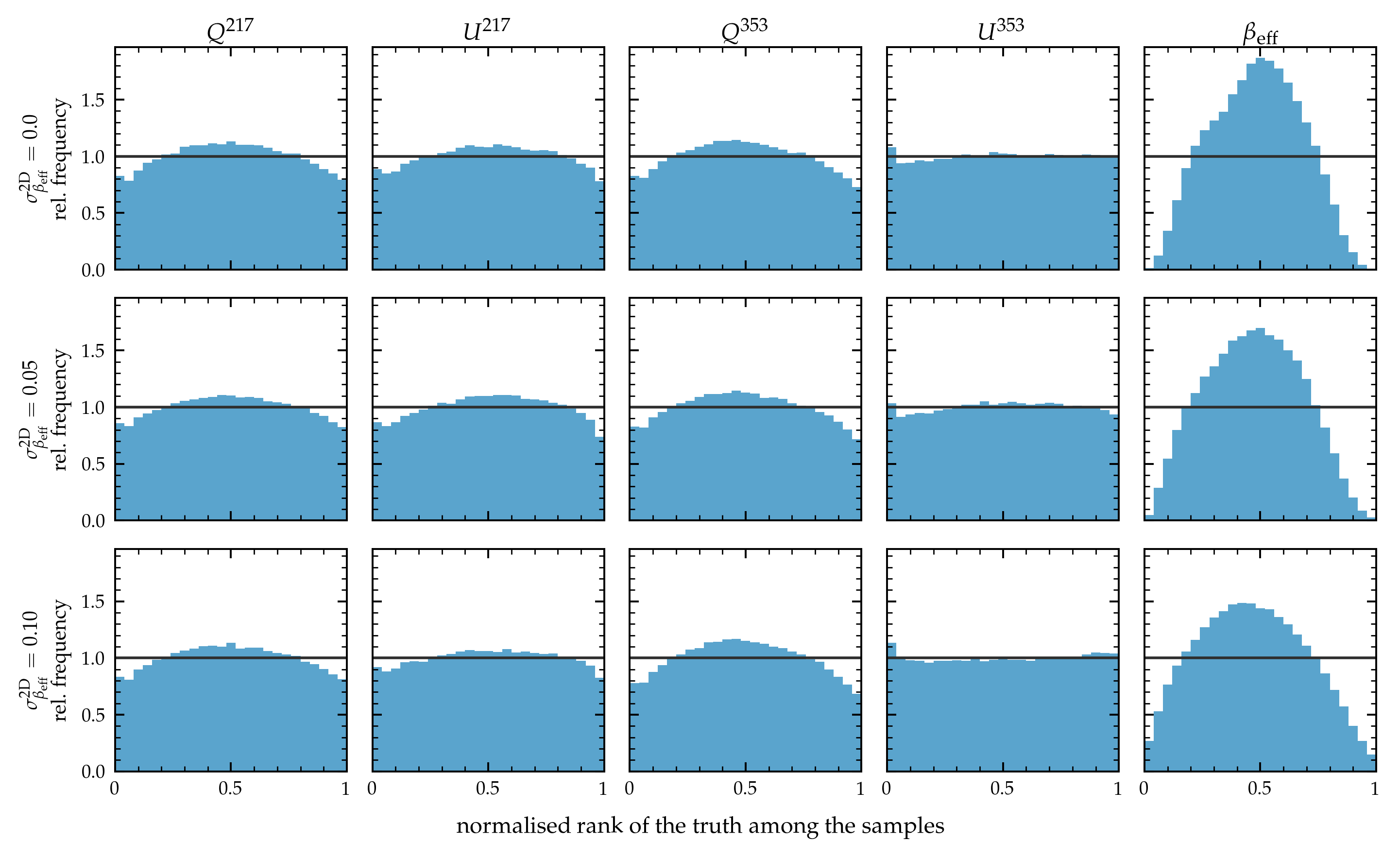}
\caption{Calibration of the posterior in pixel space. Each panel shows the
distribution over the map of the normalised rank of the true value among the
1000 posterior samples. From left to right: $Q^{217}$, $U^{217}$, $Q^{353}$,
$U^{353}$ and $\beta_{\mathrm{eff}}$. From top to bottom: simulations with
$\sbeff = 0$, $0.05$ and $0.10$. The horizontal line is the uniform distribution
expected for a calibrated posterior. An excess around 0.5 indicates
uncertainties that are too large, an excess at 0 and 1 uncertainties that are
too small, and a tilt a bias.}
\label{fig:calibration_pixel}
\end{figure*}

Figure~\ref{fig:calibration_pixel} shows the distribution of these ranks for the
four Stokes maps and for $\beta_{\mathrm{eff}}$, in the three simulations. For
the Stokes maps, it is close to uniform in the three cases, with at most a
slight excess around 0.5. Their uncertainties are thus calibrated. For
$\beta_{\mathrm{eff}}$, the ranks concentrate around 0.5 and are slightly asymmetric. Its uncertainties are thus conservative, and the samples may carry a small bias. The two results
are compatible. Each Stokes map can be calibrated on its own while their ratio
is not, if the fluctuations of the samples are less correlated between the two
frequencies than they should be. This is the effect of the residual noise
discussed in Sect.~\ref{subsec:sed_samples}, which is not the same at the two
frequencies. 

\section{Comparison with a Wiener posterior}
\label{app:wiener}

\begin{figure*}[tp]
\includegraphics[width=\textwidth]{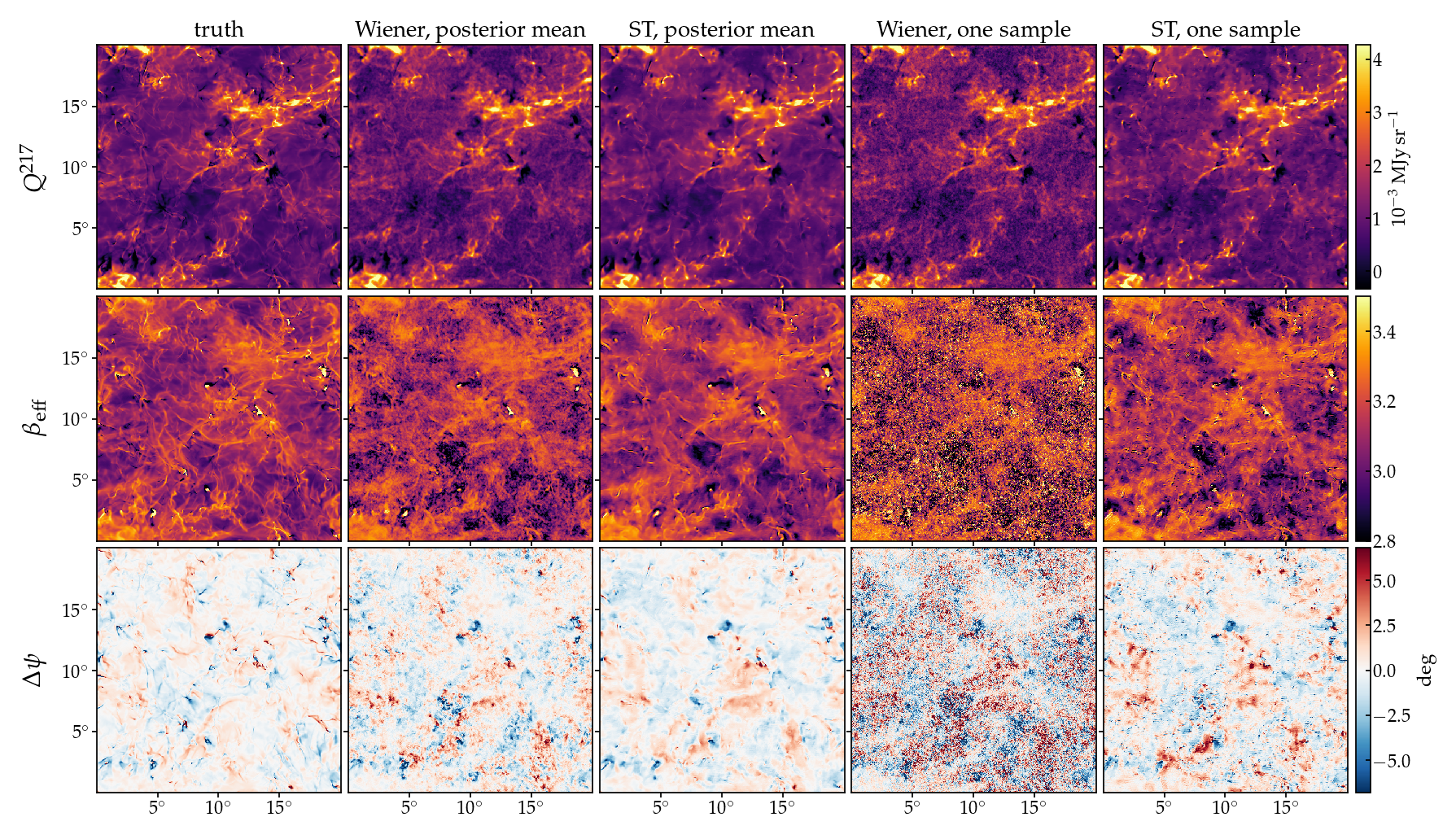}
\caption{Comparison of the Wiener and ST posteriors, for $\sbeff = 0.10$. From
left to right: truth, Wiener posterior mean, ST posterior mean, one Wiener
sample, and one ST sample. From top to bottom: $Q^{217}$,
$\beta_{\mathrm{eff}}$ and $\dpsi$. For $\beta_{\mathrm{eff}}$ and $\dpsi$, the
posterior mean is the average over the samples of the quantity computed on each
sample.}
\label{fig:wiener}
\end{figure*}

The ST models act as a non-Gaussian implicit prior on the dust emission. To assess what
this brings, we compare the ST posterior with the posterior obtained under a
Gaussian prior, on the same observation, for $\sbeff = 0.10$. With a Gaussian
prior and a Gaussian contamination, the posterior is itself Gaussian and analytical, and its
mean is the Wiener filter of the data.

We work in Fourier space, where $d(k)$ and $s(k)$ gather the five maps at the
mode $k$, and treat the modes as independent. The contamination is Gaussian,
with a $5 \times 5$ spectral matrix $\mathbf{N}_k$. We take a Gaussian prior on
the signal, with a spectral matrix $\mathbf{S}_k$. Both matrices depend only on
$|k|$, and are estimated in annuli of $|k|$. They hold all the auto- and
cross-spectra between the maps. The
matrix $\mathbf{N}_k$ is computed from the contamination model. It vanishes for
$I^{857}$, which has no contamination. The matrix $\mathbf{S}_k$ is estimated
from the observation, as its spectral matrix minus $\mathbf{N}_k$, with negative
eigenvalues set to zero. For each mode, the posterior of the signal has a mean
$\mathbf{W}_k\, d(k)$ and a covariance $\mathbf{V}_k$, with
\begin{equation}
  \mathbf{W}_k = \mathbf{S}_k \left(\mathbf{S}_k + \mathbf{N}_k\right)^{-1},
  \qquad
  \mathbf{V}_k = \mathbf{S}_k - \mathbf{W}_k\, \mathbf{S}_k \, .
\end{equation}
A sample is the posterior mean plus a Gaussian fluctuation of covariance
$\mathbf{V}_k$. The Wiener posterior thus reads
\begin{equation}
  p\left(s \mid \dtrue\right) = \prod_k
  \mathcal{N}\left(\mathbf{W}_k\, \dtrue(k),\, \mathbf{V}_k\right) .
\end{equation}

We draw 1000 samples from each posterior. As in Sect.~\ref{subsec:sed_maps},
$\beta_{\mathrm{eff}}$ and $\dpsi$ are computed on each sample, and then
averaged. Figure~\ref{fig:wiener} shows the posterior means and one sample for
both methods.

For $Q^{217}$, the posterior means of the two methods agree on large scales. The
Wiener mean, however, retains residual noise at small scales, visible in the
faint regions of the map, where the ST mean is smooth. For $\beta_{\mathrm{eff}}$ and $\dpsi$, the Wiener mean recovers only the largest structures of the ST mean. The smaller ones are lost in noise, and the fine filaments are blurred, as expected from a Gaussian prior.

A posterior mean is only a summary. The samples are a much richer object, since
they describe the whole posterior. They are what is needed to quantify
uncertainties, and to propagate them to any derived quantity
(Sect.~\ref{subsec:approximate_posterior}). It is on the samples that the two
methods differ most. A Wiener sample is the posterior mean plus isotropic
Gaussian fluctuations. These are visible in $Q^{217}$, and dominate the maps of
$\beta_{\mathrm{eff}}$ and $\dpsi$. An ST sample keeps the filamentary structure
of the dust in the three quantities, and is clearly closer to the truth.

A Gaussian prior thus gives a posterior mean that is close to the ST one on
large scales, and noisier on small scales. The main
benefit of the ST prior is in the posterior samples, which are realistic
realisations of the dust emission.

\section{Global measures of the SED variations}
\label{app:sed_amplitude}

\begin{figure*}[tp]
\includegraphics[width=\textwidth]{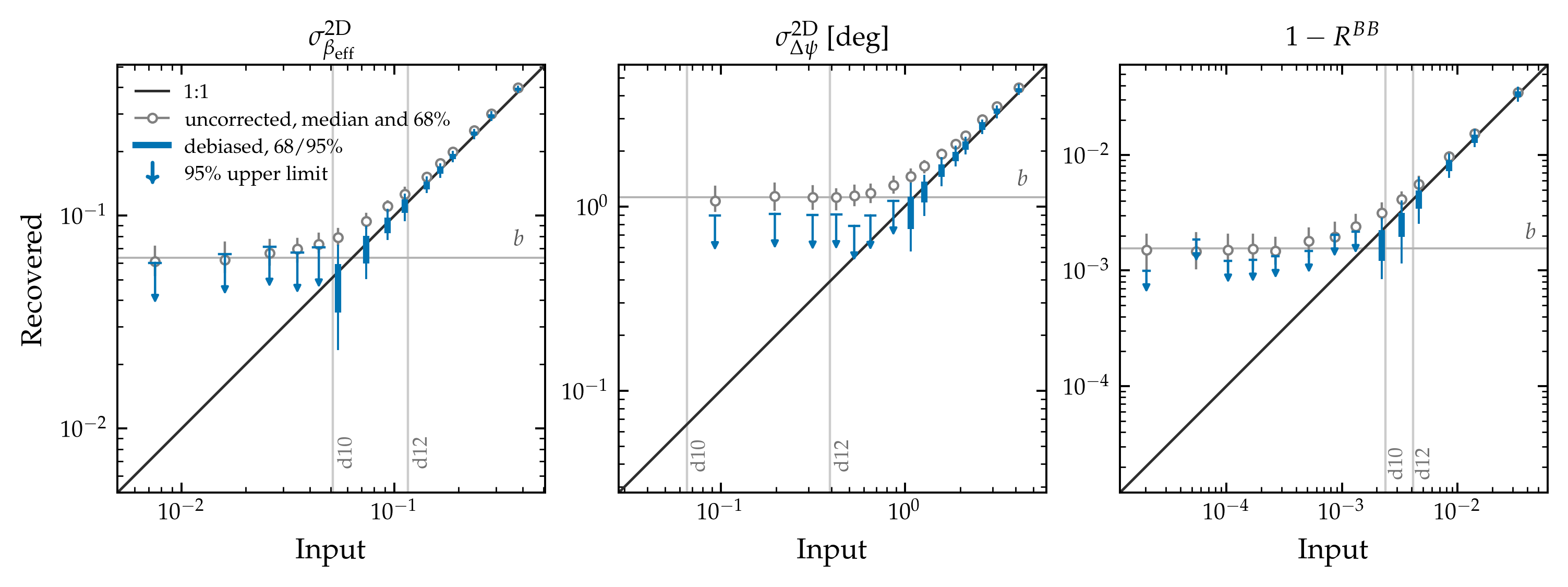}
\caption{Global measures of the SED variations computed on the posterior
samples, against their input values, for simulations spanning a range of
$\sbeta$. From left to right: standard deviations of $\beta_{\mathrm{eff}}$ and
of $\dpsi$ over the map, and decorrelation $1 - R^{BB}$. Grey circles show the
median and the 68\% interval before correction, and the horizontal line the bias
$b$ measured on the simulation with a uniform SED. Thick and thin bars show the
68\% and 95\% posterior intervals after correction. Arrows show 95\% upper
limits, when the 95\% interval includes zero. The solid line is the one-to-one relation, and the vertical lines mark the values in the \texttt{d10} and \texttt{d12} models of PySM, computed at a
resolution of $5'$ in the Chamaeleon-Musca region, a bright region at
intermediate Galactic latitudes.}
\label{fig:recovery}
\end{figure*}

Spatial variations of $\beta_{\mathrm{eff}}$ and $\dpsi$ translate into a
decorrelation of the polarised emission between the two frequencies, which is
often used as a proxy of such variations. We quantify it on the $B$-mode power
spectra through the correlation ratio \citep{PlanckL2017, Planck2020}
\begin{equation}
  R^{BB}_{\ell} = \frac{C_{\ell}^{BB}(217\times353)}
  {\sqrt{C_{\ell}^{BB}(217\times217)\, C_{\ell}^{BB}(353\times353)}} \, ,
  \label{eq:RBB}
\end{equation}
estimated with the code NaMaster \citep{Alonso2019} in a single multipole bin,
$40 \le \ell \le 600$, which we denote $R^{BB}$. Since $R^{BB}$ is expected to
lie just below unity, we use the decorrelation $1 - R^{BB}$ instead. Together
with the standard deviations $\sbeff$ and $\sdpsi$ of $\beta_{\mathrm{eff}}$ and
$\dpsi$ over the map, it gives three global measures of the SED variations.

We compute these three quantities on the posterior samples
(Eq.~\ref{eq:pushforward}), for simulations spanning a range of $\sbeta$
(Sect.~\ref{subsec:simulated_observations}), including the one with a uniform
SED. Figure~\ref{fig:recovery} shows the result. At large amplitudes, the
recovered values follow the input ones. At small amplitudes, they saturate at a
floor. This is the bias described in Sect.~\ref{subsec:sed_samples}. The
residual noise of the samples differs between the two frequencies, which adds
spurious fluctuations of $\beta_{\mathrm{eff}}$ and $\dpsi$, and a spurious
decorrelation, whatever the true variations.

To remove this bias, we assume that it is the same in all simulations. For a
standard deviation $\sigma$, the recovered value then reads
$\sigma_{\mathrm{rec}}^{2} = \sigma_{\mathrm{true}}^{2} + b^{2}$, with a
constant bias $b$. For the decorrelation, the bias adds linearly. The simulation
with a uniform SED, where the true value vanishes, gives $b$ directly. We
subtract it from each posterior sample of the other simulations.

The debiased estimates follow the input values along the one-to-one line, within
their uncertainties, over the whole range. Since $b$ is measured on a single
simulation, this agreement supports the assumption of a constant bias. When the
95\% posterior interval includes zero, only an upper limit is obtained. This is
the case below $\sbeff \simeq 0.05$, $\sdpsi \simeq 1^{\circ}$ and
$1 - R^{BB} \simeq 2\times10^{-3}$. For comparison, the vertical lines in
Fig.~\ref{fig:recovery} show the values of the three quantities in the
\texttt{d10} and \texttt{d12} models of PySM \citep{PySM}. Variations at the
level of \texttt{d12} are recovered in $\beta_{\mathrm{eff}}$ and in the
decorrelation. Those of $\dpsi$ are below the bias for both models.

On real data, no simulation with a uniform SED is available to measure $b$. It
can instead be evaluated on a null case built from the observation itself. This
null case uses the 353\,GHz maps of the point estimate
(Eq.~\ref{eq:point_estimate_loss}), which are better reconstructed than the
217\,GHz ones. They are rescaled to 217\,GHz with a uniform SED, and new
realisations $c + n$ of the contamination are added to both frequencies. We
checked on the simulations that this procedure gives the same bias as the
simulation with a uniform SED.

\section{Posterior mean and standard deviation of $\dpsi$}
\label{app:dpsi}

\begin{figure*}[tp]
\includegraphics[width=\textwidth]{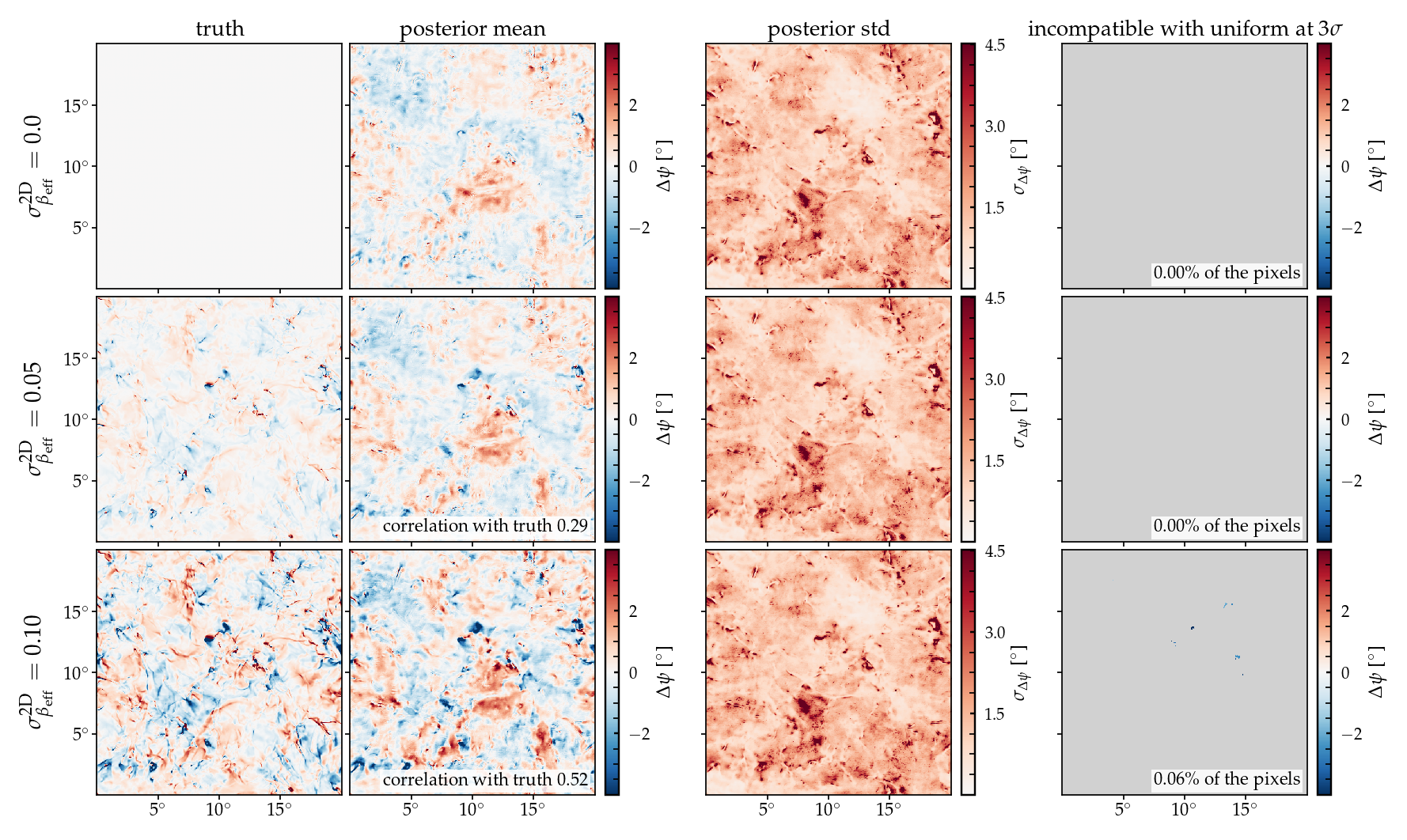}
\caption{Same as Fig.~\ref{fig:sed_maps}, for $\dpsi$. From left to right: true
map, posterior mean, posterior standard deviation $\sigma_{\dpsi}$, and
posterior mean in the pixels where it differs from zero by more than
$3\,\sigma_{\dpsi}$. The mean and standard deviation are circular. The other
pixels are shown in grey, and the fraction of pixels above the threshold is
given in each panel. The correlation coefficient between the posterior mean and
the true map is given in the second column, for the two simulations with SED
variations.}
\label{fig:dpsi_maps}
\end{figure*}

We repeat the analysis of Sect.~\ref{subsec:sed_maps} for $\dpsi$. We compute
$\dpsi(x)$ on each of the 1000 posterior samples. Since $\dpsi$ is an angle, we
take the circular mean and standard deviation over the samples. A pixel is
considered incompatible with a uniform SED when its posterior mean differs from
zero by more than three standard deviations. Figure~\ref{fig:dpsi_maps} shows
the results for the three simulations.

The posterior standard deviation is nearly the same in the three cases, as for
$\beta_{\mathrm{eff}}$. It is comparable to the true variations of $\dpsi$, or
larger. No spatial variation of $\dpsi$ is therefore detected. In the three
cases, the fraction of pixels above the threshold remains below the 0.27\%
expected by chance.

The posterior mean still carries information. For $\sbeff = 0.10$, it recovers
the most prominent structures of the true map, with a correlation coefficient of
0.52. This correlation drops to 0.29 for $\sbeff = 0.05$. The posterior mean
also shows structures in the uniform case, however, where the true map vanishes.
They have a similar amplitude to those of the two other cases, and remain within
the uncertainty.

\end{appendix}
\end{document}